\documentclass[
preprint,
aps,
prb,
floatfix,
amsmath,
amssymb]{revtex4-2}

\usepackage{graphicx}
\usepackage{booktabs}
\usepackage{xcolor}
\usepackage{needspace}
\usepackage{capt-of}
\usepackage[bookmarks=true,colorlinks=true,linkcolor=blue,unicode=true]{hyperref}
\begin{document}

\title{A quantum phase transition invisible to center projection in a \texorpdfstring{$D_4$}{D4} chain}

\author{Ji-Chong Yang}
\email{yangjichong@lnnu.edu.cn}
\thanks{Corresponding author}
\author{Gui-Qi Hu}

\affiliation{Department of Physics, Liaoning Normal University, Dalian 116029, China}
\affiliation{Center for Theoretical and Experimental High Energy Physics, Liaoning Normal University, Dalian 116029, China}

\date{September 8, 2026}

\begin{abstract}
On the $J_T=0$ axis of a two-coupling $D_4$ quantum chain, the $W_+$ degrees of freedom form a transverse-field Ising chain with a quantum critical point at $J_W=2$.
The entire center-projected distribution is unchanged across this transition.
On a ring of $N$ links, each projected configuration has probability $2^{-N}$ for every $J_W$ on this axis.
Center projection sums over $W_+$, a nontrivial one-dimensional character of $D_4$ whose sign is unchanged by multiplication by a center element.
Finite-size scaling of the gap, $W_+$ correlations, and block entanglement entropy confirms the Ising critical behavior.
At criticality, the Fisher information about $J_W$ is exactly $N(N-1)/32$ in the joint distribution of the measured links and zero after projection.
After a quench across the transition, the full-state Loschmidt rate develops cusps in the thermodynamic limit while the projected distribution remains uniform at all times.
In the sampled range $0.02\leq J_T\leq0.25$, the projected Fisher information is consistent with an approximately quadratic onset in $J_T$.
It stays below $0.46\%$ of the unprojected value in all 75 finite-size samples.
The model also distinguishes two probability equalities.
For both one-link probabilities and joint probabilities with all other links held fixed, equality within each projection class can hold without equality within each center orbit, and conversely.
\end{abstract}

\maketitle

\section{Introduction}

The center of the gauge group has a special role in non-Abelian gauge theory.
After gauge fixing, center projection replaces every link by a center element.
The projected configurations can reproduce the confining string tension even though each projected link records only a center element ~\cite{Mack:1979rq,DelDebbio:1996lih,Faber:1997rp,Kovacs:1997zy,Faber:1999sq}.
Removing the center contribution can instead eliminate the string tension and the chiral condensate~\cite{deForcrand:1999ms}.
These results motivate the center-vortex description of infrared gauge dynamics ~\cite{Wilson:1974sk,tHooft:1977hy,Polyakov:1978,Kogut:1979wt,SvetitskyYaffe:1982,TomboulisYaffe:1985,Engelhardt:1999fd,Reinhardt:2001kf,Greensite:2003bk,Greensite:2011zz,Cornwall:1979hz}.

Successful recovery of one long-distance observable does not imply that all properties of the original state can be calculated from the projected links.
Center projection is a many-to-one map assigning the same center element to several different link values.
This raises a direct question.
Can a quantum phase transition occur while the probability of every projected configuration remains unchanged?
If the answer is yes, then the expectation value of every function of the projected links is the same on the two sides, whether that function uses one link or the entire system.

We answer this question in a one-dimensional quantum chain with a $D_4$ variable on each link.
The choice is minimal and concrete.
The nontrivial center is $Z(D_4)=\{e,r^2\}$, while each projected value represents four of the eight group elements.
The link can be encoded by three bits.
One bit is the center-projected value, and the other two distinguish elements that the projection maps to the same center element.
We can therefore calculate separately the probabilities depending on the projected bit and those depending on the two bits summed over by projection.

The main result is exact.
On the $J_T=0$ axis, a bit summed over by center projection forms a transverse-field Ising chain and crosses its critical point at $J_W=2$.
The two values of this discarded bit are given by a multiplicative $\pm1$ function of the group element, called a one-dimensional character of $D_4$.
The character nevertheless takes the same value on group elements that differ by multiplication by the nontrivial center element.
The projected bit remains in an equal superposition of its two values on every link, so every one of the $2^N$ projected configurations has probability $2^{-N}$ for all $J_W$.

We test what is lost in three direct ways.
First, the gap, correlations, and entanglement entropy show that the discarded bit carries the Ising critical behavior.
Second, we use Fisher information to measure how strongly the two probability distributions change with $J_W$.
At $J_W=2$ it is $N(N-1)/32$ for the joint distribution of the measured links and zero for the projected distribution.
Third, a quench across the critical point produces cusps in the full-state Loschmidt rate, while the projected probability remains exactly uniform at all times.
These comparisons concern the same states before and after projection without relying on choosing a particular projected observable.

The numerical results for this two-coupling model come from exact diagonalization of the finite-ring Hamiltonian at the sizes listed in Sec.~\ref{sec:numerical-procedure}.
In the ordered limit defined there, the one-link probabilities of the projected bit can become unequal independently of those of the discarded bit.
Are group elements with the same center projection always equally probable on one link?
Is every group element $g$ as probable on that link as $r^2g$?
Joint probabilities of two neighboring links add a further distinction. The two values of the discarded bit can have equal one-link probabilities even when those two links are correlated.

A finite group on each link gives a finite-dimensional Hilbert space, as in standard lattice constructions~\cite{Wegner:1971dh,Kitaev:2003}.
The exact reduction below leaves two interacting Ising bits, with terms that flip either bit or both bits together.
This same type of coupling between two Ising variables occurs in quantum Ashkin--Teller models ~\cite{AshkinTeller:1943,FradkinKadanoff:1980}.

The remainder of the paper is organized as follows.
Sec.~\ref{sec:probabilities} defines the projected probability distribution and separates the equality inside one projection class at a one link from the same equality with the other links held fixed.
Sec.~\ref{sec:model} constructs the $D_4$ chain and shows that the projected probability is unchanged across the Ising transition on $J_T=0$.
Sec.~\ref{sec:numerical-procedure} states the numerical procedure.
Sec.~\ref{sec:information-loss} gives the exact and the finite-size information-loss results, and Sec.~\ref{sec:local-audit} gives the exact one-link class when either of the two interactions between neighboring links is switched off.
With both interactions present, it tests the classification numerically for four choices of their strengths.
Sec.~\ref{sec:joint-distribution} defines $F_i$ by comparing full configurations that differ on just one link.
It asks whether the configuration probability is unchanged when $g$ is replaced by any element with the same center projection, and whether it is unchanged when $g$ is replaced by $r^2g$.
The final sections compare the one-link tests with those on the joint distribution and state the range over which the quantum-chain setting applies.

\section{Probabilities before and after center projection}
\label{sec:probabilities}

\subsection{Projected configurations}

Let $G$ be a group and let $\pi:G\rightarrow Z(G)$ denote a chosen center projection.
For a measured configuration $\boldsymbol g=(g_1,\ldots,g_N)$, the projected configuration is $\boldsymbol z=(\pi(g_1),\ldots,\pi(g_N))$.
If the original configuration probability is $p_N(\boldsymbol g)$, then the probability available after projection is
\begin{equation}
p_\pi(\boldsymbol z)=
 \sum_{\boldsymbol g:\,\pi(\boldsymbol g)=\boldsymbol z}
p_N(\boldsymbol g).
 \label{eq:projected-probability}
\end{equation}
This is the joint probability distribution of all projected links.
For any function $F$ of the projected configuration, its expectation value is
\begin{equation}
 \langle F\rangle_\pi=\sum_{\boldsymbol z}
p_\pi(\boldsymbol z)F(\boldsymbol z).
 \label{eq:projected-function-expectation}
\end{equation}
Consequently, if two states have the same $p_\pi(\boldsymbol z)$ for every $\boldsymbol z$, they give the same expectation value for every such $F$.
This conclusion applies equally to a function of one projected link and to a function of all projected links.

\subsection{Internal structure of a center-projection class}

The set
\begin{equation}
T_z=\{g\in G\mid \pi(g)=z\}\label{eq:projection-class}
\end{equation}
contains all group elements with the same projected value $z$.
For a field configuration $\boldsymbol{g}=(g_1,\ldots,g_N)$ and density matrix $\rho$, define
\begin{equation}
p_N(\boldsymbol{g})=\langle \boldsymbol{g}|\rho|\boldsymbol{g}\rangle.
\label{eq:configuration-probability}
\end{equation}
The strongest form of uniformity inside the projection classes is
\begin{equation}
p_N(\ldots,g_\ell,\ldots)=p_N(\ldots,g'_\ell,\ldots)
\quad\text{if}\quad \pi(g_\ell)=\pi(g'_\ell).
\label{eq:vacuum-symmetry}
\end{equation}
Equation~(\ref{eq:vacuum-symmetry}) states that two configurations have equal probability if they differ only at one link and the two values at that link have the same projection.
Applying this equality one link at a time shows the probability also unchanged under replacement of the values at several links within their respective projection classes.
We call this property the projection-class equality.
It states clearly that even if all other links are specified, the probability cannot distinguish elements in the same projection class.

The simplest necessary local test of Eq.~(\ref{eq:vacuum-symmetry}) is the equality of the one-link probabilities $p_g$ within each class $T_z$.
Each $p_g$ is averaged over link positions. The quantity $\Delta_{\mathrm{rep}}$ of Eq.~(\ref{eq:delta-rep}) measures this equality.
To obtain $p_g$, all other links are summed over.
Equal values of $p_g$ therefore do not imply Eq.~(\ref{eq:vacuum-symmetry}), which keeps the values of all other links fixed.
Sec.~\ref{sec:joint-distribution} tests these two statements separately.

\subsection{Equality under multiplication by a center element}

For a center element $z\in Z(G)$, a center transformation acts as
\begin{equation}
g_\ell\longrightarrow z g_\ell .
 \label{eq:center-action}
\end{equation}
The usual global center transformation applies the same multiplication simultaneously to a specified set of links.
At the one-link level, invariance under this transformation implies equal probabilities for group elements related by Eq.~(\ref{eq:center-action}).
The set of elements connected in this way is called a center orbit.
Multiplication by a nontrivial center element generally connects different projection classes.
The equalities imposed by Eqs.~(\ref{eq:vacuum-symmetry}) and (\ref{eq:center-action}) therefore need not occur together.
We test both equalities for the same one-link probability distribution.

\section{\texorpdfstring{$D_4$}{D4} quantum-chain realization}
\label{sec:model}

\subsection{Group elements and order parameters}

We write
\begin{equation}
D_4=\langle r,s\mid r^4=e,\ s^2=e,\ srs=r^{-1}\rangle
\end{equation}
in the ordered basis
\begin{equation}
e,\ r,\ r^2,\ r^3,\ s,\ sr,\ sr^2,\ sr^3 .
 \label{eq:D4-basis}
\end{equation}
The center is $Z(D_4)=\{e,r^2\}$.
We choose the center projection $\pi:D_4\rightarrow Z(D_4)$ with the two classes $T_0\equiv T_e$ and $T_1\equiv T_{r^2}$ of Eq.~(\ref{eq:projection-class}),
\begin{align}
 T_0&=\{e,r,s,sr\}, & \pi(T_0)&=e,\nonumber\\
 T_1&=\{r^2,r^3,sr^2,sr^3\}, & \pi(T_1)&=r^2.
 \label{eq:T-sets}
\end{align}
Multiplication by the nontrivial center element instead partitions the group into the pairs
\begin{equation}
 \{e,r^2\},\quad \{r,r^3\},\quad
 \{s,sr^2\},\quad \{sr,sr^3\}.
 \label{eq:center-pairs}
\end{equation}
Equations~(\ref{eq:T-sets}) and (\ref{eq:center-pairs}) are different partitions of the same eight outcomes.

Let $p_g$ denote the probability of measuring $g$ on one link.
We define
\begin{align}
 \Delta_{\mathrm{rep}}
 &=\sum_{\alpha=0}^{1}\sum_{g,h\in T_\alpha}|p_g-p_h|^2,
 \label{eq:delta-rep}\\
 \Delta_Z
 &=|p_e-p_{r^2}|^2+|p_r-p_{r^3}|^2\nonumber\\
 &\quad+|p_s-p_{sr^2}|^2+|p_{sr}-p_{sr^3}|^2.
 \label{eq:delta-z}
\end{align}
We use $\Delta_{\mathrm{rep}}$ and $\Delta_Z$ as local order parameters.
The first vanishes exactly when $p_g=p_h$ for every pair $g,h$ in the same projection class.
The second vanishes exactly when $p_g=p_{r^2g}$ for every $g\in D_4$.
Because every summand in Eq.~(\ref{eq:delta-rep}) is nonnegative, writing $p(T_\alpha)=\sum_{g\in T_\alpha}p_g$ gives the exact equivalence
\begin{equation}
 \Delta_{\mathrm{rep}}=0
 \quad\Longleftrightarrow\quad
p_g=\frac{p(T_\alpha)}{4}
 \quad\text{for every }g\in T_\alpha,
 \label{eq:local-rep-equivalence}
\end{equation}
A class with $p(T_\alpha)=0$ satisfies Eq.~(\ref{eq:local-rep-equivalence}) automatically.
Thus $\Delta_{\mathrm{rep}}=0$ means exactly that the one-link probability is uniform inside each projection class.
The condition $\Delta_Z=0$ instead gives $p_g=p_{r^2g}$ for every $g$.
This is the one-link probability form of the center transformation in Eq.~(\ref{eq:center-action}).
Because Eqs.~(\ref{eq:T-sets}) and (\ref{eq:center-pairs}) group the outcomes differently, either equality can hold without the other.

We define four one-link classes $P_i$ by which order parameters vanish after taking the infinite-chain limit and then removing the source fields (Table~\ref{tab:pi-classes}).
\begin{center}
\captionof{table}{The four one-link classes $P_i$.}\label{tab:pi-classes}
\begin{tabular}{ccc}
\toprule
Class & $\Delta_{\mathrm{rep}}$ & $\Delta_Z$\\
\midrule
$P_1$ & $0$ & $0$\\
$P_2$ & $0$ & nonzero\\
$P_3$ & nonzero & $0$\\
$P_4$ & nonzero & nonzero\\
\bottomrule
\end{tabular}
\end{center}

We use the term `order parameters' because we ask which changes in these one-link probabilities signal a quantum phase transition.
In the exactly solvable case, the change from $P_1$ to $P_3$ marks the onset of Ising order in the discarded bit.
At more general couplings, the two order parameters may detect other forms of order.
We call $P_1$--$P_4$ `classes' because it remains open which other class boundaries mark a singular change in the ground state in the thermodynamic limit.
If such a transition is continuous, whether it belongs to the Ising universality class is a separate question.

The probability $p_g$ in Eqs.~(\ref{eq:delta-rep}) and (\ref{eq:delta-z}) is first averaged over link positions as in Eq.~(\ref{eq:local-probability}), with the sums over ordered pairs of group elements in Eq.~(\ref{eq:delta-rep}) not averages.
In the binary basis introduced below, the spectator bit $q$ is uniform.
Defining
\begin{equation}
m_a=\langle Z_a\rangle,\qquad m_b=\langle Z_b\rangle,\qquad m_{ab}=\langle Z_aZ_b\rangle,
 \label{eq:local-moments}
\end{equation}
gives the probability of an individual $D_4$ element,
\begin{equation}
p(q,a,b)=\frac{1+(-1)^a m_a+(-1)^b m_b +(-1)^{a+b}m_{ab}}{8}.
 \label{eq:moment-probability-reconstruction}
\end{equation}
Direct substitution gives
\begin{equation}
 \Delta_{\mathrm{rep}}=m_b^2+m_{ab}^2,
 \qquad 4\Delta_Z=m_a^2+m_{ab}^2.
 \label{eq:moment-delta-identities}
\end{equation}
Thus the three moments $(m_a,m_b,m_{ab})$ must reconstruct eight nonnegative probabilities that sum to one.
In particular, $0\leq\Delta_{\mathrm{rep}}\leq2$ and $0\leq\Delta_Z\leq1/2$, together with the necessary joint conditions $\Delta_{\mathrm{rep}}\leq1+4\Delta_Z$ and $4\Delta_Z\leq1+\Delta_{\mathrm{rep}}$.
The extrapolated moments must satisfy these probability bounds.

\subsection{Hamiltonian and exact reduction}

Let $U_h|g\rangle=|hg\rangle$ and $\Pi_g=|g\rangle\langle g|$.
The one-link kinetic operator is
\begin{equation}
K'=-\left(U_r+U_{r^{-1}}+U_{r^2}+U_s+U_{s^{-1}}\right).
 \label{eq:Kprime}
\end{equation}
Two diagonal binary observables distinguish the projection classes and the center orbits
\begin{align}
 V_T={}&\Pi_e+\Pi_r-\Pi_{r^2}-\Pi_{r^3}
+\Pi_s+\Pi_{sr}-\Pi_{sr^2}-\Pi_{sr^3},\nonumber\\
 W_+={}&\Pi_e-\Pi_r+\Pi_{r^2}-\Pi_{r^3}
+\Pi_s-\Pi_{sr}+\Pi_{sr^2}-\Pi_{sr^3}.
 \label{eq:VT-Wplus}
\end{align}

The signs of $W_+$ define a one-dimensional character of $D_4$,
\begin{equation}
 \chi_W(r^k)=(-1)^k,\qquad
 \chi_W(sr^k)=(-1)^k.
 \label{eq:W-character}
\end{equation}
Here ``character'' means a number assigned to each group element that obeys $\chi_W(gh)=\chi_W(g)\chi_W(h)$.
This character is nontrivial because $\chi_W(r)=-1$, but it does not distinguish the two center elements because $\chi_W(e)=\chi_W(r^2)=1$.
Equivalently, $\chi_W(r^2g)=\chi_W(g)$ for every $g\in D_4$.
Thus $W_+$ records a specific part of the $D_4$ group structure that center projection sums over.

On a periodic ring of $N$ links we study
\begin{align}
 H(J_T,J_W)={}&\sum_{\ell=1}^{N}K'_{\ell}
-J_T\sum_{\ell=1}^{N}V_{T,\ell}V_{T,\ell+1}\nonumber\\
 &-J_W\sum_{\ell=1}^{N}W_{+,\ell}W_{+,\ell+1},
 \label{eq:hamiltonian}
\end{align}
with periodic indexing.
A subscript $\ell$ labels the link on which the operator acts.
The model has two independent global $\mathbb Z_2$ operations that reverse all $V_T$ signs or all $W_+$ signs.
It is also symmetric under $J_T\leftrightarrow J_W$ accompanied by interchange of the $a$ and $b$ bits.

The apparent local dimension eight can be reduced exactly.
Assign $|g\rangle=|qab\rangle$ according to
\begin{align}
 |e\rangle&=|000\rangle, & |r\rangle&=|001\rangle,\nonumber\\
 |r^2\rangle&=|010\rangle, & |r^3\rangle&=|011\rangle,\nonumber\\
 |s\rangle&=|100\rangle, & |sr\rangle&=|101\rangle,\nonumber\\
 |sr^2\rangle&=|110\rangle, & |sr^3\rangle&=|111\rangle.
 \label{eq:binary-basis}
\end{align}
With Pauli matrices $X$ and $Z$,
\begin{align}
 K'&=(-2X_q)\otimes I_{ab}+I_q\otimes K_{ab},\nonumber\\
 K_{ab}&=-\left(X_a+X_b+X_aX_b\right),\label{eq:K-tensor}\\
 V_T&=Z_a, & W_+&=Z_b.
 \label{eq:VW-tensor}
\end{align}

The Hamiltonian acting on the $q$ bits is independent of both couplings and has the unique product ground state $|+\rangle_q^{\otimes N}$.
Consequently,
\begin{equation}
|\Psi\rangle=|+\rangle_q^{\otimes N}\otimes|\psi_{ab}\rangle,
 \label{eq:factorized-ground-state}
\end{equation}
and only the $4^N$-dimensional Hamiltonian acting on $a$ and $b$ must be diagonalized.

This factorization makes the role of each binary variable explicit.
The bit $a$ labels the two projection classes, and multiplication by $r^2$ flips $a$ while leaving $q$ and $b$ fixed.
The pair $(q,b)$ labels the four elements inside a projection class.
The fixed factor $|+\rangle_q^{\otimes N}$ gives equal probabilities for the two values of every $q$ bit.
Whether the probabilities are equal under a $b$ flip within a projection class or under an $a$ flip within a center orbit depends on $|\psi_{ab}\rangle$.
The reduced Hamiltonian therefore retains both probability equalities tested in Eqs.~(\ref{eq:delta-rep}) and (\ref{eq:delta-z}).

\subsection{An exact transition with an unchanged projected distribution}
\label{sec:invisible-transition}

The $J_T=0$ axis gives a direct answer to the question posed in the Introduction.
On this axis, every $X_{a,\ell}$ commutes with the Hamiltonian.
We can therefore fix all of their eigenvalues, $X_{a,\ell}=x_\ell=\pm1$.
For a fixed choice $\boldsymbol x$, the Hamiltonian acting on the $b$ bits is
\begin{equation}
H_b(\boldsymbol x)=-\sum_\ell x_\ell -\sum_\ell(1+x_\ell)X_{b,\ell} -J_W\sum_\ell Z_{b,\ell}Z_{b,\ell+1}.
 \label{eq:sector-hamiltonian}
\end{equation}

Relative to the choice $x_\ell=+1$ at every link,
\begin{equation}
H_b(\boldsymbol x)-H_b(\boldsymbol +) =2\sum_{\ell:x_\ell=-1}(I+X_{b,\ell})\geq0.
 \label{eq:positive-sector-difference}
\end{equation}
The difference is positive semidefinite, so no choice of $\boldsymbol x$ has a lower ground-state energy than the all-$+$ choice.
To see the strictness of the inequality for any $x_\ell=-1$, suppose the two lowest energies equal.
A ground state for $H_b(\boldsymbol x)$ would then also be a ground state for $H_b(\boldsymbol +)$ and would be annihilated by every $I+X_{b,\ell}$ that appears in Eq.~(\ref{eq:positive-sector-difference}).

For every $J_W\geq0$, the negative $X_b$ terms connect every pair of $Z_b$ basis configurations through a sequence of one-bit flips.
The ground state of $H_b(\boldsymbol +)$ is therefore unique, and all of its amplitudes in that basis can be chosen strictly positive.
The condition $(I+X_{b,\ell})|\psi\rangle=0$ would instead require the amplitudes of two configurations related by an $X_{b,\ell}$ flip to have opposite signs.
The assumed equality is therefore impossible.

Including the already separated $q$ bits, the finite-ring ground state has the exact form
\begin{equation}
|\Psi(J_W)\rangle= |+\rangle_q^{\otimes N}|+\rangle_a^{\otimes N} |\psi_{\rm I}(J_W)\rangle_b,
 \label{eq:axis-ground-state}
\end{equation}
where $|\psi_{\rm I}\rangle_b$ is the ground state of
\begin{equation}
H_{\rm I}=-2\sum_\ell X_{b,\ell} -J_W\sum_\ell Z_{b,\ell}Z_{b,\ell+1}.
 \label{eq:ising-axis-hamiltonian}
\end{equation}
This is the transverse-field Ising chain.
In the thermodynamic limit it has a quantum critical point at $J_W=2$~\cite{Sachdev:2011}.
If a positive field coupled to $Z_b$ is removed after taking the infinite-chain limit, then $\langle Z_b\rangle=0$ for $J_W<2$ and $\langle Z_b\rangle>0$ for $J_W>2$.

The center projection in Eq.~(\ref{eq:T-sets}) retains the $a$ bit and sums over $q$ and $b$.
Equation~(\ref{eq:axis-ground-state}) therefore gives
\begin{equation}
p_\pi(\boldsymbol a)=2^{-N}
 \quad\text{for every }\boldsymbol a\text{ and every }J_W.
 \label{eq:uniform-projected-distribution}
\end{equation}
Tracing out the $q$ and $b$ bits gives the $a$-bit density matrix $|+\rangle_a\langle+|^{\otimes N}$ for every $J_W$.
Separately, Eq.~(\ref{eq:uniform-projected-distribution}) states that measuring the $a$ bits gives the same probability distribution below, at, and above the Ising critical point.
For any function of the projected links, whether it depends on one link or on all $N$ links,
\begin{equation}
 \langle F(\pi(g_1),\ldots,\pi(g_N))\rangle
=2^{-N}\sum_{\boldsymbol a}F(\boldsymbol a),
 \label{eq:projected-observable-invariance}
\end{equation}
which is independent of $J_W$.
The expectation value of every such function is therefore the same on the two sides of the transition.

\section{Numerical procedure}
\label{sec:numerical-procedure}

We study the model at zero temperature, so every probability below is calculated from its ground state.
The couplings $J_T$ and $J_W$ and the sources $h_T$ and $h_W$ are dimensionless, measured in units of the one-link kinetic operator $K'$ of Eq.~(\ref{eq:Kprime}).

\subsection{One-link probabilities in the infinite-system limit}

For a translation-invariant ground state, the ordinary one-link probability is
\begin{equation}
p_g=\frac{1}{N}\sum_{\ell=1}^{N}
 \langle \Pi_{g,\ell}\rangle .
 \label{eq:local-probability}
\end{equation}

On a finite ring, the exact ground state is unchanged by each of the two global $\mathbb Z_2$ operations, so the one-link probabilities related by either operation are equal at every coupling.
They become unequal once the infinite-system limit is taken with a source present, because the source selects one of the two symmetry-related states.
To calculate the selected probabilities, we add positive uniform fields,
\begin{align}
 H_N(h_T,h_W)={}&H_N-h_T\sum_{\ell}V_{T,\ell}
-h_W\sum_{\ell}W_{+,\ell},
 \label{eq:source-hamiltonian}
\end{align}
and define the physical local quantities by
\begin{equation}
 \Delta_0=\lim_{h_T,h_W\to0^+}\lim_{N\to\infty}
 \Delta(N;h_T,h_W).
 \label{eq:ordered-limits}
\end{equation}
Here $\Delta$ stands for either $\Delta_{\mathrm{rep}}$ or $\Delta_Z$, and the subscript $0$ marks the ordered limit.
The fields select the solution with positive $V_T$ and $W_+$ expectation values.
At fixed couplings $J_T,J_W$, we first take $N\to\infty$ with $h_T,h_W>0$.
We then let the coefficients $h_T$ and $h_W$ of the one-link source terms in Eq.~(\ref{eq:source-hamiltonian}) tend to zero from above and use the limiting order parameters to assign $P_i$.

\subsection{Thermodynamic and zero-source limits}

The calculation contains periodic sizes $N=4,6,8,10,12$ \begin{equation} (h_T,h_W)=(h,h),\ (2h,h),\ (h,2h),\qquad h\in\{0.20,0.10,0.05,0.025,0.0125\}.
 \label{eq:source-fields}
\end{equation}  Further sources are added at the four couplings
\begin{equation}
(J_T,J_W)=(0.25,0.25),\ (2.25,0.75),\ (0.75,2.25),\ (2,2),
 \label{eq:audited-couplings}
\end{equation}  The analysis uses the three moments in Eq.~(\ref{eq:local-moments}).  The two order parameters are quadratic combinations of the same moments in Eq.~(\ref{eq:moment-delta-identities}), so extrapolating them separately can produce a pair outside the feasibility region defined below Eq.~(\ref{eq:moment-delta-identities}), whereas extrapolating the moments and reconstructing the probabilities keeps the reconstructed distribution in the simplex and the pair inside that region.

At each fixed nonzero source, each moment is fitted linearly in $1/N$ on the windows $N=4,6,8,10,12$ and $N=6,8,10,12$.
The three intercepts are then converted to all eight probabilities with Eq.~(\ref{eq:moment-probability-reconstruction}).
A fixed-source fit is retained only if the reconstructed distribution lies in the probability simplex.

The zero-source continuation is also performed on the three moments.
Each moment $m\in\{m_a,m_b,m_{ab}\}$ is fitted by a polynomial in the source field,
\begin{equation}
m(h)=\sum_{j=0}^{n}a_jh^j,\qquad (n,\text{fields})=(2,\text{all}),\ (2,\text{largest removed}),\ (3,\text{all}),
 \label{eq:zero-source-fits}
\end{equation}
where $n$ is the degree, $a_j$ are the least-squares coefficients at the fields used, and $a_0$ is the zero-source value of $m$.
The largest field is removed before the fixed-source feasibility filter is applied.
A polynomial of degree $n$ is accepted only with at least $n+2$ usable fields, so every accepted fit has at least one residual degree of freedom.

Either extrapolation, in $1/N$ or in $h$, can move $(m_a,m_b,m_{ab})$ outside the simplex.
There the reconstruction of Eq.~(\ref{eq:moment-probability-reconstruction}) returns a negative probability for some configuration, and the order parameters read from them describe no probability distribution.
We therefore impose the following criterion on the zero-source values of $(m_a,m_b,m_{ab})$ for each fit,
\begin{equation}
1+(-1)^a m_a+(-1)^b m_b+(-1)^{a+b}m_{ab}\ \ge\ 0,
 \qquad (a,b)\in\{0,1\}^2,
 \label{eq:criterion}
\end{equation}
Only zero-source values of $(m_a,m_b,m_{ab})$ that satisfy the criterion in Eq.~(\ref{eq:criterion}) are used to assign $P_i$.
A missing fit, an exactly determined interpolation, or a zero-source value of $(m_a,m_b,m_{ab})$ that violates the criterion in Eq.~(\ref{eq:criterion}) is reported as unresolved.

A variant is one combination of the sources in Eq.~(\ref{eq:source-fields}), the fits in Eq.~(\ref{eq:zero-source-fits}), and one of the two size windows, $N=4,6,8,10,12$ and $N=6,8,10,12$.
The second omits $N=4$ so that the two windows test whether the extrapolation is sensitive to the smallest fitted size. With three sources and three fits, each coupling has $2\times3\times3=18$ variants.

\begin{figure*}[t]
\includegraphics[width=0.98\textwidth]{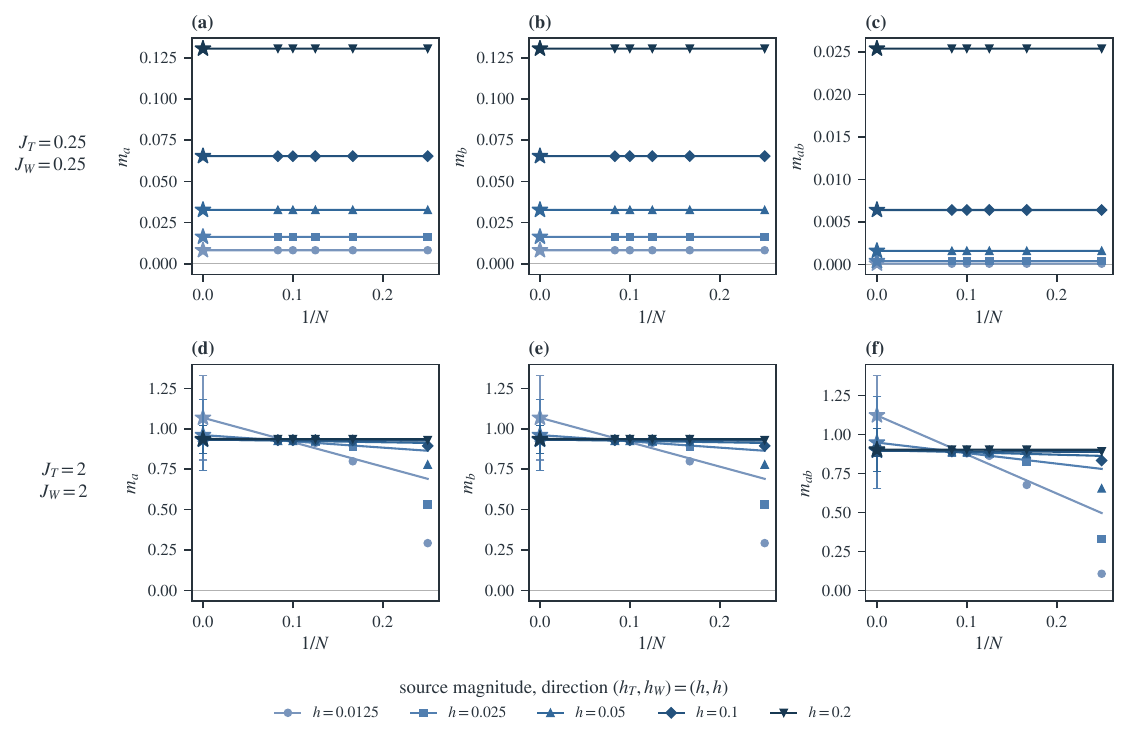}
\caption{Fixed-source extrapolation of the three moments at $(J_T,J_W)=(0.25,0.25)$ (top) and $(2,2)$ (bottom).  Symbols are the measured moments at the five source magnitudes $h$ with $(h_T,h_W)=(h,h)$. Lines are linear fits in $1/N$ over $N=6,8,10,12$. Stars mark the intercepts, and the bars their shift when $N=4$ is included.  At $(2,2)$ the intercept at the smallest source lies outside $[-1,1]$, one reason why the moments are extrapolated and then checked rather than the order parameters.}
\label{fig:moment-fixed-source}
\end{figure*}

\begin{figure*}[t]
\includegraphics[width=0.98\textwidth]{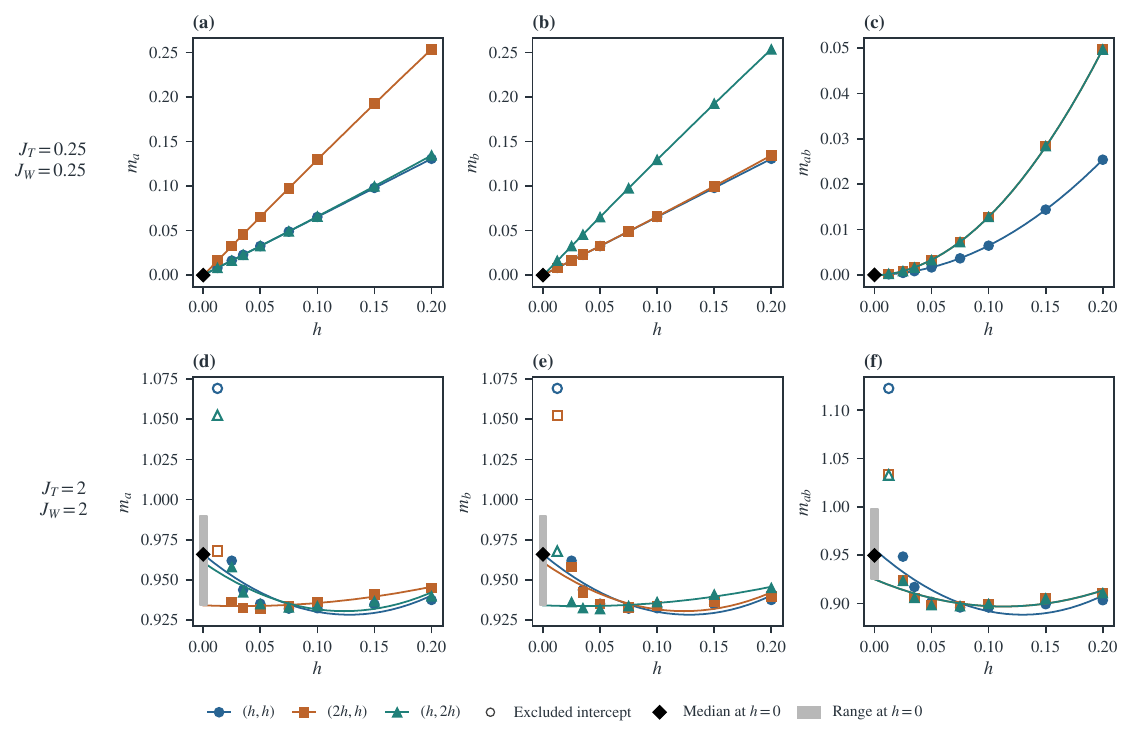}
\caption{Zero-source extrapolation of the three moments at $(J_T,J_W)=(0.25,0.25)$ (top) and $(2,2)$ (bottom). At each $h>0$ the symbols give the fixed-source intercepts from $N=6,8,10,12$ for the three directions $(h_T,h_W)$ in the legend. Filled symbols enter the quadratic fits shown by the curves. Open symbols mark excluded intercepts for which the three moments give a negative reconstructed probability. At $h=0$, each diamond and gray bar give the median and full range of that moment over all accepted fits from both size windows. All 18 fits are accepted at $(0.25,0.25)$ and give moments consistent with zero. At $(2,2)$ the nine fits omitting $N=4$ give nonzero moments in all three directions. None of the nine fits including $N=4$ is accepted.}
\label{fig:moment-zero-source}
\end{figure*}

Figures~\ref{fig:moment-fixed-source} and~\ref{fig:moment-zero-source} show the two extrapolation steps at $(0.25,0.25)$ and $(2,2)$.
At the first point both size windows yield physical zero-source fits.
At the second, only the window that omits $N=4$ yields such fits.

\section{Static and dynamical information lost under center projection}
\label{sec:information-loss}

The exact result on the $J_T=0$ axis proves that center projection misses the transition.
We now measure what it misses.
By the critical mode we mean the zero-momentum mode of the discarded variable $W_+$.
We first show that this is the mode whose gap closes at the Ising point $J_W=2$.
We then compare how strongly the original and projected probabilities change with $J_W$.
Finally, we compare their time dependence after a sudden change of $J_W$.

\subsection{The critical mode carried by \texorpdfstring{$W_+$}{W+}}

For $A\in\{V_T,W_+\}$, define the equal-time correlation and its Fourier transform by
\begin{align}
 C_A(d)&=\frac{1}{N}\sum_{\ell=1}^N
 \langle A_\ell A_{\ell+d}\rangle,\nonumber\\
 S_A(k)&=\sum_{d=0}^{N-1}\mathrm{e}^{-\mathrm{i}kd}C_A(d).
 \label{eq:character-correlations}
\end{align}
We write $C_T$ and $S_T$ for $A=V_T$, and $C_W$ and $S_W$ for $A=W_+$.
Thus $S_A(0)/N=\langle (N^{-1}\sum_{\ell=1}^N A_\ell)^2\rangle$.
On the $J_T=0$ axis, Eq.~(\ref{eq:axis-ground-state}) reduces these quantities exactly to those of the transverse-field Ising chain.

\begin{figure*}[t]
\includegraphics[width=0.98\textwidth]{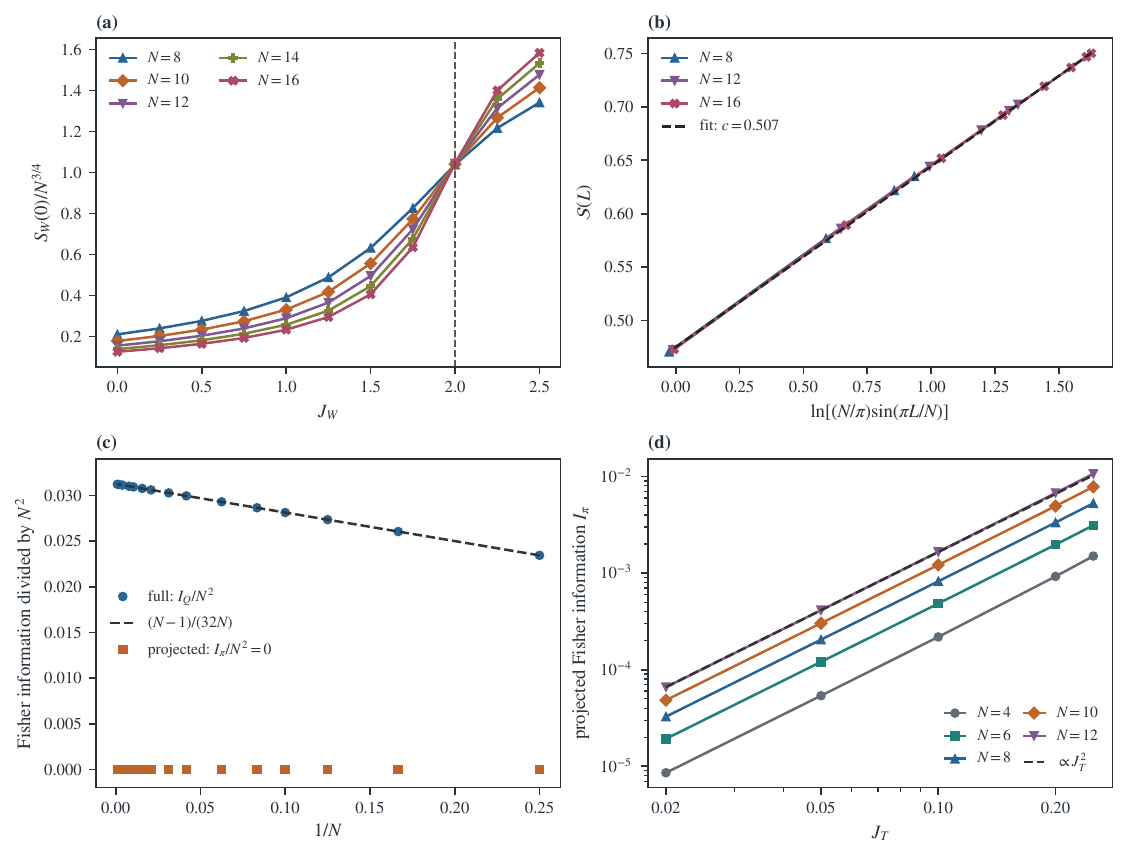}
\caption{Static information in the $W_+$ mode and its loss under center
projection. (a) The zero-momentum correlation $S_W(0)$, scaled by the Ising critical power.
The dashed line marks $J_W=2$. (b) Block entanglement at $J_W=2$.
The dashed line is the $N=16$ fit to Eq.~(\ref{eq:entanglement-scaling}). (c) At $J_T=0$ and $J_W=2$, the scaled Fisher information is $I_Q/N^2=(N-1)/(32N)$ for the full state (dashed line) and $I_\pi/N^2=0$ after projection. (d) At $J_W=2$ and in the sampled small-$J_T$ window, the projected Fisher information is consistent with an approximately quadratic onset.
Every point in (d) uses $N=4,6,8,10,12$ data and three ground-state calculations at $J_W-0.01,J_W,J_W+0.01$.}
\label{fig:information-loss}
\end{figure*}

Fig.~\ref{fig:information-loss}(a) shows $S_W(0)/N^{3/4}$.
Curves for different $N$ cross near $J_W=2$, as expected when $S_W(0)/N\propto N^{-1/4}$ at the Ising critical point.
Log-linear fits at $J_W=2$ over the seven sizes $N=4,6,\ldots,16$ give a gap proportional to $N^{-1.0082(14)}$ and $S_W(0)/N\propto N^{-0.2391(7)}$, where the parentheses give the standard error of each fitted exponent.
The exact reduction in Sec.~\ref{sec:invisible-transition} gives access to all seven sizes.
The source-field calculation in Sec.~\ref{sec:numerical-procedure} uses five sizes, up to $N=12$.
The fitted decay exponents are close to the Ising values $1$ and $1/4$, providing a finite-size check of the reduction.

The entanglement entropy gives a separate check.
For a contiguous block of $L$ links, it is
\begin{equation}
 \mathcal S(L)=-\operatorname{Tr}\rho_L\ln\rho_L,
 \label{eq:entanglement-entropy}
\end{equation}
where $\rho_L$ is obtained by tracing out the rest of the ring.
Here $\mathcal S(L)$ is the entanglement entropy, distinct from the structure factor $S_A(k)$ of Eq.~(\ref{eq:character-correlations}).
At a one-dimensional critical point with periodic boundaries,
\begin{equation}
 \mathcal S(L)=\frac{c}{3}\ln\!\left[
 \frac{N}{\pi}\sin\!\left(\frac{\pi L}{N}\right)\right]+\text{constant},
 \label{eq:entanglement-scaling}
\end{equation}
where $c$ measures the number of low-energy critical degrees of freedom ~\cite{CalabreseCardy:2004}.
A fit of Eq.~(\ref{eq:entanglement-scaling}) to the $N=16$ data over $L=1,\ldots,8$ in Fig.~\ref{fig:information-loss}(b) gives $c=0.5072(16)$, where the parenthesis is the standard error of the fitted slope, approaching the Ising value $1/2$.
The discarded $W_+$ variable therefore carries the gap closing, the growing spatial correlations, and the critical entanglement of an Ising chain.

\subsection{How much dependence on \texorpdfstring{$J_W$}{JW} survives}

For a probability distribution $p(x)$, we measure its response to $J_W$ by the Fisher information
\begin{equation}
I[p]=\sum_x\frac{[\partial_{J_W}p(x)]^2}{p(x)}.
 \label{eq:classical-fisher}
\end{equation}
It is zero exactly when the distribution is locally unchanged as $J_W$ varies.
We write $I_{\rm full}=I[p_N]$ and $I_\pi=I[p_\pi]$.
For the ground-state vector, the corresponding quantum Fisher information is
\begin{equation}
I_Q=4\left(\langle\partial_{J_W}\Psi|\partial_{J_W}\Psi\rangle -|\langle\Psi|\partial_{J_W}\Psi\rangle|^2\right)
 \label{eq:quantum-fisher}
\end{equation}
~\cite{ZanardiPaunkovic:2006,YouLiGu:2007}.
It measures the response of the full quantum state, including both probabilities and phases.
The finite-ring ground state used here has real, positive amplitudes in the measured basis.
Writing $p(x)=\Psi(x)^2$ gives $\partial_{J_W}p(x)=2\Psi(x)\partial_{J_W}\Psi(x)$, while normalization gives $\langle\Psi|\partial_{J_W}\Psi\rangle=0$.
Substitution in Eq.~(\ref{eq:classical-fisher}) then gives $I_{\rm full}=I_Q$.
In this model, $p_N$ retains all of the ground state's response to $J_W$.

For the off-axis numerical samples we evaluate derivatives with a symmetric difference of width $\delta J_W=0.01$ at $N=4,6,8,10,12$, $J_T=0.02,0.05,0.10,0.20,0.25$, and $J_W=1.75,2.00,2.25$.
The exact-axis results below are analytic.
As a separate check, we calculate the state overlap $|\langle\Psi(J_W-\delta J_W)|\Psi(J_W+\delta J_W)\rangle|$ and the probability overlap
\begin{equation}
B_\pi=\sum_{\boldsymbol a}\sqrt{ p_\pi^-(\boldsymbol a)p_\pi^+(\boldsymbol a)}.
 \label{eq:projected-fidelity}
\end{equation}
Here $p_\pi^\pm(\boldsymbol a)$ denotes the probability of the same configuration $\boldsymbol a$ at $J_W\pm\delta J_W$.
For a small $\delta J_W$, each overlap equals $1-I(\delta J_W)^2/2$ to leading order, with $I_Q$ or $I_\pi$ as appropriate.
The measured overlaps match this relation. The largest deviation of $B_\pi$ from it is $3.9\times10^{-13}$.

On the exact axis, Eq.~(\ref{eq:uniform-projected-distribution}) immediately gives
\begin{equation}
I_\pi=0.
 \label{eq:zero-projected-fisher}
\end{equation}
At $J_W=2$, the Ising solution gives
\begin{equation}
I_Q=I_{\rm full}=\frac{N(N-1)}{32}.
 \label{eq:critical-fisher-exact}
\end{equation}
$I_{\rm full}$ therefore grows as $N^2$, while $I_\pi=0$.
Fig.~\ref{fig:information-loss}(c) shows both results.

The exact invisibility no longer holds when $J_T>0$, because the $a$ and $b$ bits then interact.
In the sampled small-$J_T$ window, the projected Fisher information is consistent with an approximately quadratic onset.

Fits of $I_\pi\propto J_T^\gamma$ over $J_T=0.02,0.05,0.10,0.20,0.25$ give $2.006\leq\gamma\leq2.043$, with mean $\gamma=2.019$.
The fifteen fits cover the five sizes of Sec.~\ref{sec:numerical-procedure} and the three values $J_W=1.75,2.00,2.25$.
Each has a standard error between $0.002$ and $0.013$, so each fitted value lies more than two standard errors above $\gamma=2$. The spread measures the drift with $N$ and $J_W$.
Fig.~\ref{fig:information-loss}(d) shows the data at $J_W=2$.
Across the $75=5\times5\times3$ samples at $N=4,6,8,10,12$, $J_T=0.02,\ldots,0.25$ and $J_W=1.75,2.00,2.25$, the largest observed ratio is $I_\pi/I_{\rm full}=4.58\times10^{-3}$, at $N=4$, $J_T=0.25$ and $J_W=2.25$.
The value is the maximum of those 75 samples.

Table~\ref{tab:fisher-information} gives the comparison at $N=12$ and $J_W=2$.
The last column is the fraction of $I_{\rm full}$ that remains after projection.
\begin{table}[b]
\caption{Fisher information at $N=12$ and $J_W=2$.}
\label{tab:fisher-information}
\begin{ruledtabular}
\begin{tabular}{cccc}
$J_T$ & $I_{\rm full}$ & $I_\pi$ & $I_\pi/I_{\rm full}$\\
\hline
$0$    & $4.12500$ & $0$                 & $0$\\
$0.02$ & $4.12393$ & $6.59\times10^{-5}$ & $1.60\times10^{-5}$\\
$0.10$ & $4.12519$ & $1.66\times10^{-3}$ & $4.02\times10^{-4}$\\
$0.25$ & $4.13107$ & $1.07\times10^{-2}$ & $2.58\times10^{-3}$\\
\end{tabular}
\end{ruledtabular}
\end{table}

The projected correlations show where this small response first appears.
At $N=12$ and $J_W=2$, the nearest-neighbor value $C_T(1)$ grows from $0.00666$ at $J_T=0.02$ to $0.08376$ at $J_T=0.25$.
At the largest separation on the ring, $C_T(6)$ ranges only from $3.0\times10^{-12}$ to $1.2\times10^{-5}$.
Thus, over the sampled range, the first visible change in the projected distribution is in short-distance correlations, not in long-distance order of the projected bit.

\subsection{A quench that remains invisible after projection}

The same loss occurs in real-time evolution.
Prepare the ground state $|\Psi_i\rangle$ at $J_W=J_W^i$, suddenly change the coupling to $J_W^f$, and evolve with the final Hamiltonian $H_f=H(J_T,J_W^f)$.
The Loschmidt rate is
\begin{equation}
 \lambda_N(t)=-\frac{1}{N}\ln\left|
 \langle\Psi_i|\mathrm{e}^{-\mathrm{i}H_f t}|\Psi_i\rangle\right|^2.
 \label{eq:loschmidt-rate}
\end{equation}
It measures how rapidly the time-evolved state becomes distinguishable from the initial state.
A cusp that survives as $N\to\infty$ is called a dynamical quantum phase transition~\cite{HeylPolkovnikovKehrein:2013}.

\begin{figure*}[t]
\includegraphics[width=0.98\textwidth]{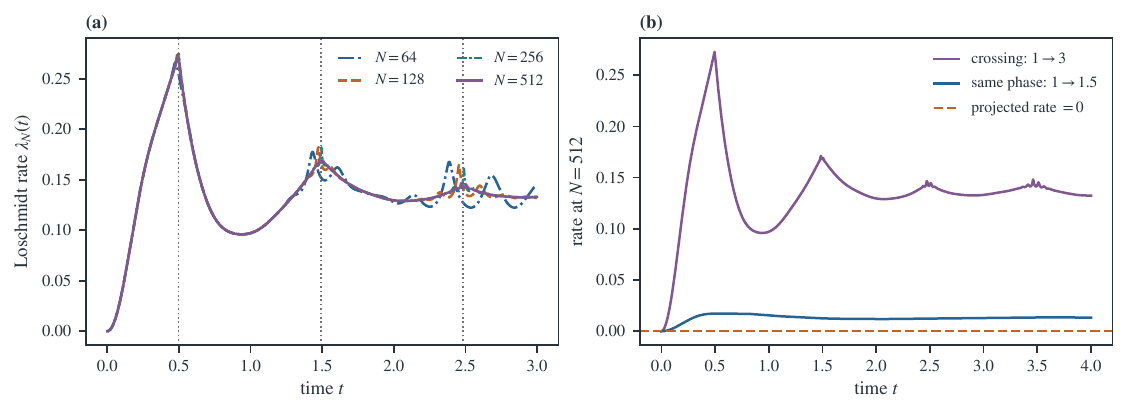}
\caption{Quench dynamics on the $J_T=0$ axis.  (a) The full-state Loschmidt
rate after the quench $J_W:1\to3$.
The dotted lines are the exact infinite-chain cusp times.
Increasing $N$ sharpens the finite-size curves near these times. (b) At $N=512$, the crossing quench has cusps, whereas the quench $J_W:1\to1.5$ within the disordered phase is smooth.
The projected probability is uniform for both quenches and at all times, so its distributional rate $\lambda_\pi(t)$ is zero.}
\label{fig:dqpt}
\end{figure*}

At $J_T=0$, a quench from $J_W^i=1$ to $J_W^f=3$ crosses the equilibrium critical point.
Fig.~\ref{fig:dqpt}(a) shows cusps sharpening at the exact infinite-chain critical times.
By contrast, the quench from $1$ to $1.5$ stays within the disordered phase and gives the smooth curve in Fig.~\ref{fig:dqpt}(b).
On this axis the rate in Eq.~(\ref{eq:loschmidt-rate}) is a product over the free-fermion modes of Eq.~(\ref{eq:ising-axis-hamiltonian}), evaluated at each finite $N$.
The sizes $N=64,128,256,512$ in Fig.~\ref{fig:dqpt} therefore come from this exact expression.

Throughout either evolution, the $a$ factor remains $|+\rangle_a^{\otimes N}$ because every $X_{a,\ell}$ is conserved on this axis.
Hence $p_\pi(\boldsymbol a,t)=2^{-N}$ at every time.
To display this fact on the same scale, define the overlap of the initial and time-dependent projected probabilities by
\begin{align}
 B_\pi(t)&=\sum_{\boldsymbol a}\sqrt{
p_\pi(\boldsymbol a,0)p_\pi(\boldsymbol a,t)},\nonumber\\
 \lambda_\pi(t)&=-\frac{1}{N}\ln B_\pi(t)^2.
 \label{eq:projected-time-rate}
\end{align}
Here $B_\pi(t)$ is the Bhattacharyya overlap of two projected probability distributions.
It is not the quantum-state Loschmidt overlap in Eq.~(\ref{eq:loschmidt-rate}).
On this axis $B_\pi(t)=1$ and $\lambda_\pi(t)=0$ at every time.
The full state therefore shows a dynamical transition while the entire projected probability distribution remains unchanged.

\section{\texorpdfstring{Exact and numerical results for the one-link order parameters}{Exact and numerical results for the one-link order parameters}}
\label{sec:local-audit}

The exact axes check the numerical procedure against analytic values.
On $J_T=0$, removal of the source after the thermodynamic limit gives
\begin{equation}
 \Delta_Z=0,\qquad
 \Delta_{\mathrm{rep}}=
 \begin{cases}
 0,&0\leq J_W\leq2,\\
 [1-(2/J_W)^2]^{1/4},&J_W>2.
 \end{cases}
 \label{eq:exact-local-axis}
\end{equation}
In the disordered phase ($0\leq J_W<2$), the two values of the discarded bit are equally probable on one link ($P_1$).
In the ordered phase ($J_W>2$), the source selects one sign of $W_+$ and the one-link probabilities become unequal ($P_3$).
The exchanged axis has $\Delta_{\mathrm{rep}}=0$ and $\Delta_Z=[1-(2/J_T)^2]^{1/4}/4$ for $J_T>2$.

\begin{figure*}[t]
\includegraphics[width=0.98\textwidth]{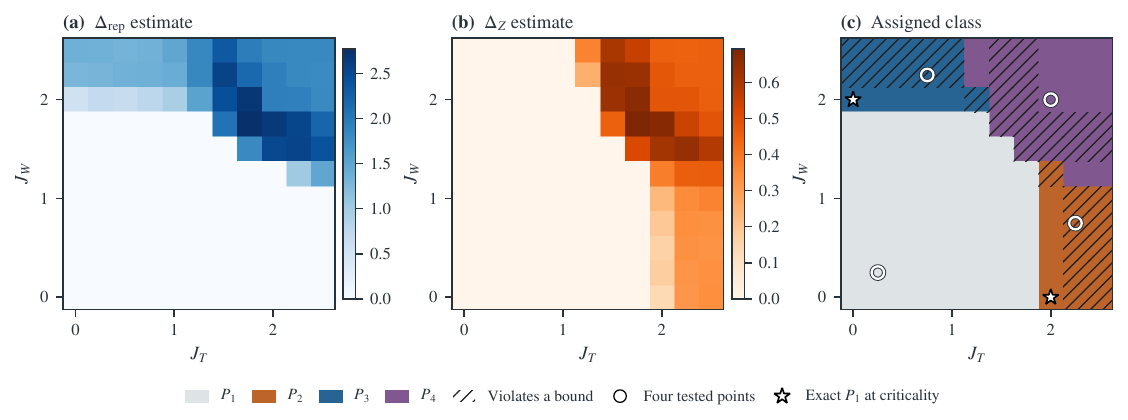}
\caption{One-link classes from separate extrapolations of the two order parameters. Panels (a) and (b) show the extrapolated $\Delta_{\mathrm{rep}}$ and $\Delta_Z$ on the $11\times11$ grid. In (c) the colors give the $P_i$ assignments obtained from these estimates. Hatching marks the 37 points where the pair of estimates violates at least one of the probability bounds following Eq.~(\ref{eq:moment-delta-identities}). Stars mark the exact critical points $(0,2)$ and $(2,0)$. Both belong to $P_1$, although separate extrapolations assign them to $P_3$ and $P_2$, respectively. Open circles mark the four points tested in Fig.~\ref{fig:v5-local-review}(c).}
\label{fig:local-phase-map}
\end{figure*}

\begin{figure*}[t]
\includegraphics[width=0.98\textwidth]{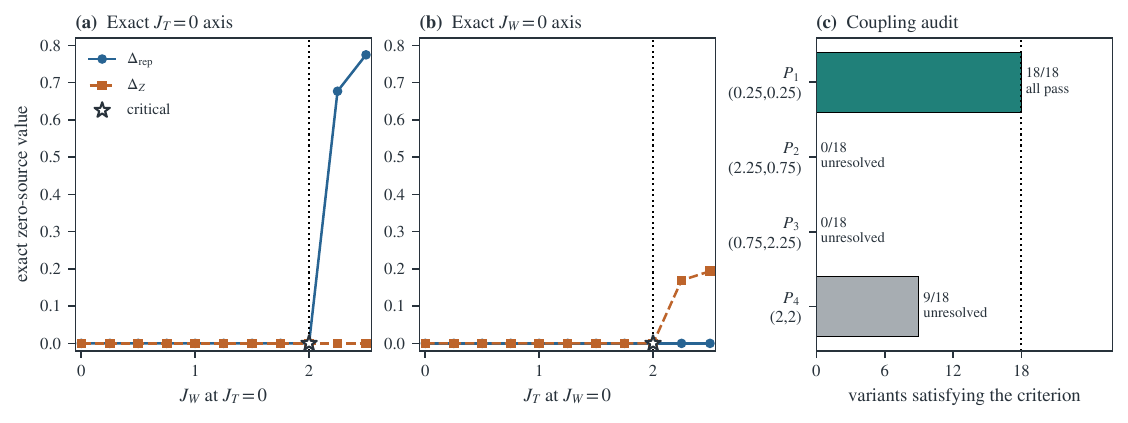}
\caption{Exact one-link order parameters for $J_T=0$ or $J_W=0$ and numerical tests of $P_i$ at four points with $J_T>0$ and $J_W>0$.
(a) Exact zero-source order parameters on $J_T=0$.
The star marks the Ising critical point at $J_W=2$, where both local order parameters vanish ($P_1$). (b) The exchanged exact axis. (c) Number of zero-source variants that pass the final probability-simplex check at the couplings of Eq.~(\ref{eq:audited-couplings}).
The labels in (c) give the assignments from Fig.~\ref{fig:local-phase-map}(c).
The counts give the number of acceptable fits out of 18. }
\label{fig:v5-local-review}
\end{figure*}

We use Fig.~\ref{fig:local-phase-map} to select four points with $J_T>0$ and $J_W>0$ for a test of their $P_i$ assignments.
Four grid points become unresolved when the finite-size fit is changed.
Fig.~\ref{fig:v5-local-review}(c) gives, for each coupling in Eq.~(\ref{eq:audited-couplings}), the number of variants that satisfy the criterion in Eq.~(\ref{eq:criterion}).

Fig.~\ref{fig:local-phase-map}(c) shows why these assignments require a check.
Even on the two exactly solvable axes, extrapolating $\Delta_{\mathrm{rep}}$ and $\Delta_Z$ separately assigns a nonzero order parameter at each critical point, where both quantities vanish.

The moment-first reanalysis uses 4632 fixed-source fits.
Of these, 3885 reconstruct valid probabilities and 747 do not.
At the second stage, 1684 of the 2736 zero-source values of $(m_a,m_b,m_{ab})$ satisfy the criterion in Eq.~(\ref{eq:criterion}), 59 do not, and 993 lack the residual freedom required for the zero-source fit.

At $(0.25,0.25)$, all 18 fits give both local order parameters consistent with zero ($P_1$).
At $(2.25,0.75)$ and $(0.75,2.25)$, none of the 18 fits at either point yields a physical zero-source distribution, leaving the proposed $P_2$ and $P_3$ assignments unresolved.
At $(2,2)$, all nine fits using $N=6,8,10,12$ yield valid probabilities and two nonzero order parameters ($P_4$).
Including $N=4$ leaves no valid fit, so the $P_4$ assignment depends on the size window.
These four tests leave the boundaries between one-link classes undetermined for $J_T>0$ and $J_W>0$.

\section{One-link equality versus joint-probability equality}
\label{sec:joint-distribution}

\subsection{A two-link counterexample}

A two-link probability distribution gives an explicit counterexample. Equal one-link probabilities inside a projection class need not give equal probabilities for the two links held together.
Use the binary basis in Eq.~(\ref{eq:binary-basis}) and define
\begin{equation}
p_2(q_1a_1b_1,q_2a_2b_2)=
 \begin{cases}
  1/8,& a_1=a_2=0\ \text{and}\ b_1=b_2,\\
  0,& \text{otherwise},
 \end{cases}
 \label{eq:counterexample-distribution}
\end{equation}
where all variables are binary.
This normalized distribution is obtained by measuring the pure state
\begin{equation}
|\Phi\rangle=\frac{1}{\sqrt8}
 \sum_{q_1,q_2,b=0}^{1}
|q_1 0 b\rangle\otimes|q_2 0 b\rangle.
 \label{eq:counterexample-state}
\end{equation}

On either link, the four elements of $T_0$ each have marginal probability $1/4$, while all four elements of $T_1$ have probability zero.
Equation~(\ref{eq:local-rep-equivalence}) therefore gives $\Delta_{\mathrm{rep}}=0$.

Nevertheless, since $e=|000\rangle$ and $r=|001\rangle$ belong to the same projection class,
\begin{equation}
p_2(e,e)=\frac18,
 \qquad p_2(r,e)=0.
 \label{eq:counterexample-inequality}
\end{equation}
The first link's $b$ bit is fixed once the second link is known, although that correlation disappears after the second link is summed out.

The $q$ bits are already exactly uniform in this example, so the failure is not removed by the factorization in Eq.~(\ref{eq:factorized-ground-state}).
Thus equal one-link probabilities inside a projection class do not imply equal joint probabilities when another link is held fixed.
In this example, each value of $b_1$ has marginal probability $1/2$, while $b_1=b_2$ with probability one.

We now test the same distinction between one-link and joint probabilities in the ground state of the $D_4$ chain.

\subsection{Quantities that test the joint probabilities}

The one-link quantities in Eqs.~(\ref{eq:delta-rep}) and (\ref{eq:delta-z}) test probabilities obtained after all other links have been summed over.
We now define two quantities that instead keep the configuration at the other links fixed.

Write $p_N(\boldsymbol e;g)$ for the probability of the configuration with environment $\boldsymbol e\in D_4^{N-1}$ and element $g$ at link $\ell$.
For a projection class $T_\alpha$, define
\begin{align}
w_{\ell\alpha}(\boldsymbol e)
 &=\sum_{g\in T_\alpha}p_N(\boldsymbol e;g),\nonumber\\
p_{\ell\alpha}(g\mid\boldsymbol e)
 &=\frac{p_N(\boldsymbol e;g)}
{w_{\ell\alpha}(\boldsymbol e)},\qquad g\in T_\alpha.
 \label{eq:full-rep-conditional}
\end{align}
Terms with zero weight are omitted.
We measure the deviation from equal probabilities with the conditional relative entropy, a Kullback--Leibler (KL) divergence,
\begin{equation}
 \mathcal K_{\mathrm{rep}}(N)
=\frac{1}{N}\sum_{\ell=1}^{N}
 \sum_{\boldsymbol e,\alpha}w_{\ell\alpha}(\boldsymbol e)
D_{\mathrm{KL}}\!\left[ p_{\ell\alpha}(\cdot\mid\boldsymbol e)\middle\|u_{T_\alpha}
 \right],
 \label{eq:full-rep-kl}
\end{equation}
where $u_{T_\alpha}(g)=1/4$.
We use
\begin{equation}
D_{\mathrm{KL}}(p\|u)=\sum_g p(g)\ln\frac{p(g)}{u(g)},
 \qquad 0\ln0=0.
 \label{eq:kl-definition}
\end{equation}
The quantity in Eq.~(\ref{eq:full-rep-kl}) is nonnegative and vanishes if and only if
\begin{equation}
p_N(\boldsymbol e;g)=p_N(\boldsymbol e;g')
 \quad\text{whenever}\quad \pi(g)=\pi(g')
 \label{eq:full-rep-equivalence}
\end{equation}
for every link and every environment.
Equation~(\ref{eq:full-rep-equivalence}) is Eq.~(\ref{eq:vacuum-symmetry}) with every other link fixed, and it is this form that the rest of the section tests; Eq.~(\ref{eq:local-rep-equivalence}) is its one-link marginal.
For the two-link distribution in Eq.~(\ref{eq:counterexample-distribution}), Eq.~(\ref{eq:full-rep-kl}) gives $\mathcal K_{\mathrm{rep}}(2)=\ln2>0$.

The analogous construction for center symmetry uses the four center orbits
\begin{equation}
 \mathcal O_Z=\big\{\{e,r^2\},\{r,r^3\},
 \{s,sr^2\},\{sr,sr^3\}\big\}.
 \label{eq:center-orbits-full}
\end{equation}
For $O\in\mathcal O_Z$, let
\begin{align}
 w_{\ell O}(\boldsymbol e)&=\sum_{g\in O}p_N(\boldsymbol e;g),\nonumber\\
p_{\ell O}(g\mid\boldsymbol e)
 &=\frac{p_N(\boldsymbol e;g)}{w_{\ell O}(\boldsymbol e)}.
\end{align}
The center-orbit counterpart of Eq.~(\ref{eq:full-rep-kl}) is
\begin{equation}
 \mathcal K_Z(N)
=\frac{1}{N}\sum_{\ell=1}^{N}
 \sum_{\boldsymbol e,O}w_{\ell O}(\boldsymbol e)
D_{\mathrm{KL}}\!\left[ p_{\ell O}(\cdot\mid\boldsymbol e)\middle\|u_O
 \right],
 \label{eq:full-z-kl}
\end{equation}
where $u_O(g)=1/2$.
Its vanishing is equivalent to
\begin{equation}
p_N(\boldsymbol e;g)=p_N(\boldsymbol e;r^2g)
 \label{eq:full-z-equivalence}
\end{equation}
for every link and every environment.
Equations~(\ref{eq:full-rep-kl}) and (\ref{eq:full-z-kl}) therefore distinguish equality inside a projection class from equality along a center orbit at the level of $p_N(\boldsymbol g)$.

The condition $\mathcal K_Z=0$ is stronger than ordinary global center symmetry.
Global center symmetry compares configurations after a center transformation is applied to the full relevant set of links.
Equation ~(\ref{eq:full-z-equivalence}) instead remains true when one link is changed while every other link is kept fixed.
The quantity $\mathcal K_Z$ tests this link-by-link form.

Table~\ref{tab:fi-classes} defines four joint-distribution classes $F_i$ by which of the two quantities $\mathcal K_{\mathrm{rep},0}$ and $\mathcal K_{Z,0}$ vanish.
As for $P_i$, we use the term `classes' for $F_i$ because identifying a class boundary as a phase boundary requires evidence of a ground-state transition in the thermodynamic limit.
\begin{center}
\captionof{table}{The four joint-distribution classes $F_i$.}\label{tab:fi-classes}
\setlength{\tabcolsep}{9pt}
\begin{tabular}{ccc}
\toprule
Class & $\mathcal K_{\mathrm{rep},0}$ & $\mathcal K_{Z,0}$\\
\midrule
$F_1$ & $0$ & $0$\\
$F_2$ & $0$ & nonzero\\
$F_3$ & nonzero & $0$\\
$F_4$ & nonzero & nonzero\\
\bottomrule
\end{tabular}
\end{center}
The $P_i$ classes record which of the two probability equalities hold on one link after summing over all configurations of the other links.
The $F_i$ classes record which equalities hold for every fixed configuration of the other links.

In the binary basis, $\mathcal K_{\mathrm{rep}}>0$ means that the conditional probability of $b_\ell$ is not $1/2$ for at least one set of values of the other bits with nonzero probability.
This can occur even when the unconditional one-link probabilities of $b_\ell=0$ and $b_\ell=1$ are equal.
Center projection cannot retain this dependence because Eq.~(\ref{eq:projected-probability}) sums over every $b$ configuration.

\subsection{Exact reduction and nested blocks}

The exact factorization in Eq.~(\ref{eq:factorized-ground-state}) makes $\mathcal K_{\mathrm{rep}}(N)$ and $\mathcal K_Z(N)$ accessible without constructing an $8^N$-component state.
Write
\begin{equation}
p_N(\boldsymbol q,\boldsymbol a,\boldsymbol b) =2^{-N}p_N^{ab}(\boldsymbol a,\boldsymbol b).
 \label{eq:full-probability-reduction}
\end{equation}
Here $p_N^{ab}(\boldsymbol a,\boldsymbol b)$ is the marginal obtained by summing $p_N(\boldsymbol q,\boldsymbol a,\boldsymbol b)$ over all $\boldsymbol q$.
The $q$ bits already have the uniform conditional distribution required inside each projection class.
Consequently,
\begin{align}
 \mathcal K_{\mathrm{rep}}(N)
 &=\ln2-\frac{1}{N}\sum_{\ell=1}^{N}
H_{\mathrm{Sh}}\!\left(B_\ell\mid\boldsymbol A,
 \boldsymbol B_{\bar\ell}\right),\nonumber\\
 \mathcal K_Z(N)
 &=\ln2-\frac{1}{N}\sum_{\ell=1}^{N}
H_{\mathrm{Sh}}\!\left(A_\ell\mid\boldsymbol B,
 \boldsymbol A_{\bar\ell}\right).
 \label{eq:full-conditional-entropies}
\end{align}
Here $H_{\mathrm{Sh}}$ is the Shannon conditional entropy and the bar means that the specified bit is omitted.
The first line measures whether a $b$ bit remains uniform after the complete $a$ configuration and every other $b$ bit are known.
The second asks the exchanged question for an $a$ bit.
Both quantities can be accumulated directly from pairs of probabilities whose reduced-basis indices differ by the corresponding one-site bit flip.
Their evaluation is $O(N4^N)$ and does not require a new diagonalization once the ground-state vector is available.

We also compare probabilities for blocks of different sizes.
Let $\mathcal K_{\mathrm{rep}}^{(L)}$ and $\mathcal K_Z^{(L)}$ denote the same conditional-entropy deficits formed from the joint marginal on a nested contiguous block of $L$ links.
The measured link is conditioned on the remaining $L-1$ links in that block.
Conditioning on a larger block cannot increase the conditional entropy, and hence
\begin{align}
 \mathcal K_X^{(1)}&\leq\mathcal K_X^{(2)}\leq\cdots
 \leq\mathcal K_X^{(N)}, & X&\in\{\mathrm{rep},Z\}.
 \label{eq:full-block-hierarchy}
\end{align}
The $L=1$ endpoint is a relative-entropy version of the ordinary one-link test, whereas $L=N$ gives $\mathcal K_X^{(N)}$ itself.

\subsection{Ordered limits and numerical classification}

At fixed block length and nonzero source, the thermodynamic limit is taken before the sources are removed, as in Eq.~(\ref{eq:ordered-limits}).
The limits of $\mathcal K_X^{(N)}$ are defined by
\begin{equation}
 \mathcal K_{X,0}
=\lim_{L\to\infty}\lim_{h_T,h_W\to0^+}
 \lim_{N\to\infty}
 \mathcal K_X^{(L)}(N;h_T,h_W).
 \label{eq:full-ordered-limits}
\end{equation}
Here and below, $X\in\{\mathrm{rep},Z\}$.
The calculation uses the same system sizes, source directions, coupling grid, and fit variations as the one-link analysis.
At each fixed $L$ and source, the $N\to\infty$ limit is taken first.
The zero-source continuation then gives the block quantity, and increasing $L$ determines whether the one-link equality survives conditioning on an arbitrarily large measured environment.
The two limits in Eq.~(\ref{eq:full-ordered-limits}) determine $F_i$.

Eq.~(\ref{eq:full-block-hierarchy}) is an entropy inequality and therefore holds at each $N$, each source, and each $L$.
Wherever the three limits in Eq.~(\ref{eq:full-ordered-limits}) exist, the same ordering holds after those limits are taken, and the last step becomes simple. If the lower end of the numerical range is positive at any fixed $L$, then the $L\to\infty$ limit must also be positive.
No fit in $1/L$ is needed for that conclusion.
A zero requires equality for every $L$.
In this model the required zeros follow exactly from the Hamiltonian.
When $J_W=0$, flipping $b_\ell$ at any one link leaves the Hamiltonian unchanged, so $\mathcal K_{\mathrm{rep},0}=0$.
When $J_T=0$, the corresponding local $a_\ell$ flip gives $\mathcal K_{Z,0}=0$.

\subsection{Numerical results}

\begin{figure*}[t]
\includegraphics[width=0.98\textwidth]{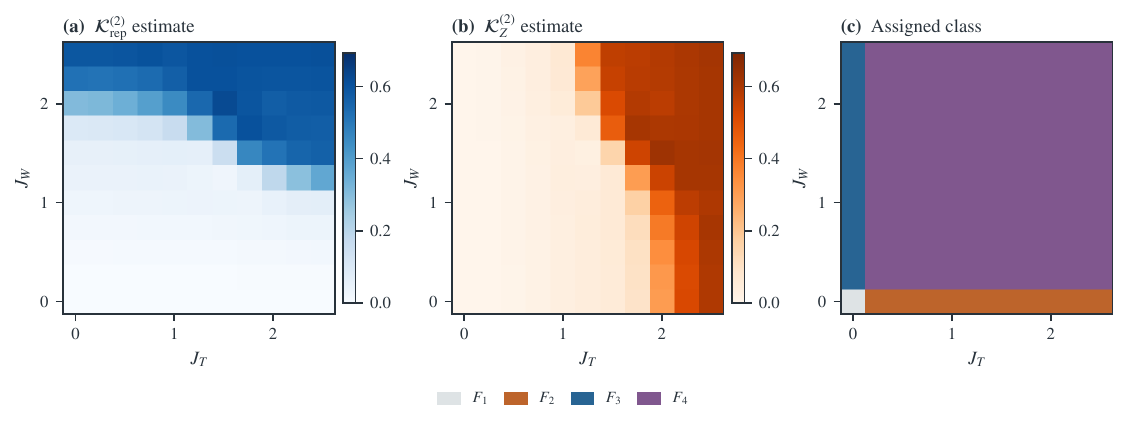}
\caption{Joint-distribution classes $F_i$ on the $11\times11$ coupling grid.  Each square is
one coupling pair $(J_T,J_W)$.
The left panel tests equal probabilities within each projection class.
The middle panel tests equal probabilities within each center orbit.
In both panels, zero means equal probabilities.
A larger value means a larger difference.
The values are shown after taking $N\to\infty$ and then removing the source fields.
The right panel gives the resulting class $F_i$.
The origin is $F_1$, the horizontal axis with $J_T>0$ is $F_2$, the vertical axis with $J_W>0$ is $F_3$, and every sampled point with both couplings positive is $F_4$.}
\label{fig:joint-distribution-results}
\end{figure*}

Fig.~\ref{fig:joint-distribution-results} shows the result on the $11\times11$ coupling grid.
The first two panels show the $L=2$ quantities after the $N\to\infty$ and zero-source limits.
We display $L=2$ because it is the smallest block that can reveal a correlation between two links.
It is also sufficient to decide whether $\mathcal K_X^{(N)}$ is nonzero.
By Eq.~(\ref{eq:full-block-hierarchy}), a positive $\mathcal K_X^{(2)}$ is a positive lower bound on $\mathcal K_X^{(N)}$ and on its ordered limit $\mathcal K_{X,0}$.

{\setlength{\emergencystretch}{2em}
All 100 points with $J_T>0$ and $J_W>0$ have both $L=2$ ranges above zero.
The smallest lower bound is $1.87\times10^{-3}$, at $(J_T,J_W)=(0.25,0.25)$.
On the horizontal axis, $\mathcal K_{\mathrm{rep},0}=0$ exactly and $\mathcal K_Z^{(2)}>0$ at all ten points with $J_T>0$.
On the vertical axis the two statements are exchanged.
At the origin both quantities vanish.
The grid therefore labels one point $F_1$, ten points $F_2$, ten points $F_3$, and one hundred points $F_4$.
These counts classify the 121 sampled couplings by the two zero/nonzero tests in Eq.~(\ref{eq:full-ordered-limits}).\par}

On the $J_T=0$ axis, the one-link class changes from $P_1$ to $P_3$ across the Ising transition.
The sampled points at positive $J_W$ on both sides belong to $F_3$.
At $J_T=0$, the one-link quantity $\Delta_{\mathrm{rep}}$ remains zero for $0<J_W<2$.
The probabilities of $b_\ell=0$ and $b_\ell=1$ are equal.
Nevertheless, $\mathcal K_{\mathrm{rep}}^{(2)}$ is positive at every sampled nonzero $J_W$, beginning with $0.00196$ at $J_W=0.25$.
Thus, for at least one pair $(b_\ell,b_{\ell+1})$, the joint probability differs from the product of the two one-link probabilities throughout the sampled interval $0<J_W<2$.
For $J_W>2$, the one-link probabilities also become unequal after taking the limits in Eq.~(\ref{eq:ordered-limits}).
Center projection sums over every $b$ configuration, so neither the two-link dependence below $J_W=2$ nor the unequal one-link probabilities above $J_W=2$ occur in $p_\pi(\boldsymbol a)$.
Table~\ref{tab:class-couplings} lists one coupling from each class.

\begin{center}
\begin{minipage}{\linewidth}
\centering
\captionof{table}{One coupling from each class $F_1$--$F_4$ and the $L=2$ values of $\mathcal K_{\mathrm{rep}}^{(2)}$ and $\mathcal K_Z^{(2)}$ after the two numerical limits.  Brackets give the full range obtained by changing the finite-size and source-field fits.  For a quantity that is exactly zero by symmetry, the bracket gives the numerical upper bound.}
\label{tab:class-couplings}
\small
\setlength{\tabcolsep}{6pt}
\begin{tabular}{@{}cccc@{}}
\toprule
Class & $(J_T,J_W)$ & $\mathcal K_{\mathrm{rep}}^{(2)}$ & $\mathcal K_Z^{(2)}$\\
\midrule
$F_1$ & $(0,0)$ & $0\ [<3.0\times10^{-5}]$ & $0\ [<3.0\times10^{-5}]$\\
$F_2$ & $(2.25,0)$ & $0\ [<8.6\times10^{-6}]$ & $0.518\ [0.496,0.521]$\\
$F_3$ & $(0,2.25)$ & $0.518\ [0.496,0.521]$ & $0\ [<8.6\times10^{-6}]$\\
$F_4$ & $(2.00,2.00)$ & $0.570\ [0.551,0.594]$ & $0.570\ [0.551,0.594]$\\
\bottomrule
\end{tabular}
\end{minipage}
\end{center}

These values give all four probability-equality classes within the sampled grid.
The exact local flip symmetries establish the corresponding zeros on the axes.
A positive fitted lower bound at fixed $L=2$ and block monotonicity together supply numerical evidence for a nonzero large-$L$ quantity.
The numerical lower bound at $L=2$ depends on the extrapolations to infinite chain length and to zero source.
These $L=2$ values show that equal one-link probabilities do not imply equal probabilities when the other links are fixed.
On the vertical axis, in particular, $p_\pi(\boldsymbol a)=2^{-N}$ for every $J_W$, while the two-link probabilities of neighboring $b$ bits already depend on $J_W$ below the transition.

\section{Discussion}

On the $J_T=0$ axis, $p_\pi(\boldsymbol a)=2^{-N}$ for every $J_W$.
Equation ~(\ref{eq:projected-function-expectation}) then proves that the expectation value of any function of the projected links is independent of $J_W$.
This includes functions that depend on all $N$ links.
Meanwhile, the $b$ bits in the original ground state form a transverse-field Ising chain with a critical point at $J_W=2$.
The discarded variable is the $D_4$ character $\chi_W$.
It is nontrivial on the group, but it is unchanged by multiplication by $r^2$.
The result is therefore tied to a precise distinction inside $D_4$.
Knowing the projected center element does not determine all group characters that can order.

The added measurements show that the loss is not confined to an order parameter.
The discarded variable contains the Ising gap closing, correlation scaling, and entanglement scaling.
At criticality $I_{\rm full}\propto N^2$, while $I_\pi=0$.
A quench across the same critical point produces cusps in the full-state Loschmidt rate while leaving $p_\pi(\boldsymbol a)$ unchanged.
Static and time-dependent tests therefore give the same conclusion.

For small nonzero $J_T$, the projected and discarded bits interact and the projected probability begins to depend on $J_W$.
In the sampled small-$J_T$ window its Fisher information is consistent with an approximately quadratic onset, and the visible change first appears in short-distance correlations of the projected bit.
Across the reported finite-size samples and parameter window, the largest observed $I_\pi/I_{\rm full}$ is below $0.46\%$.
Exact invisibility on the axis is thus accompanied by a nearby region in which the projection is sensitive to the transition but retains only a small part of the available response.

The exact axes and the one-link results at the couplings of Eq.~(\ref{eq:audited-couplings}) express a related, but logically separate, classification in terms of measured probabilities.
The $a$ bit specifies the projected center element, whereas $q$ and $b$ distinguish group elements mapped to that element.
In $P_3$, $\Delta_{\mathrm{rep}}>0$ and $\Delta_Z=0$.
Probabilities inside a projection class are unequal, while probabilities related by multiplication by $r^2$ are equal.
In $P_2$ these two statements are reversed, and in $P_4$ both quantities are nonzero.
Thus the one-link probability inequalities associated with $a$ and $b$ can occur separately, even though the Hamiltonian contains the coupled flip $X_aX_b$.

The calculation of Sec.~\ref{sec:joint-distribution} adds a distinction that one-link probabilities cannot make.
Along $J_T=0$ and $0<J_W<2$, the two values of $b_\ell$ have equal one-link probabilities, but $\mathcal K_{\mathrm{rep}}^{(2)}>0$.
By its definition, this means that the conditional probability of one $b$ bit depends on the value of a neighboring bit.
For $J_W>2$, the two one-link probabilities also become unequal in the limit of Eq.~(\ref{eq:ordered-limits}).
Equation ~(\ref{eq:projected-probability}) sums over $b$ in both cases, and therefore gives the same uniform $p_\pi(\boldsymbol a)$ throughout.

The Hilbert space of the quantum chain is the tensor product of the eight-dimensional Hilbert spaces of its links.
The model imposes no Gauss-law constraint and contains no plaquette term.
A next step is therefore to study a $D_4$ lattice gauge Hamiltonian.
One would first restrict the states to those that satisfy Gauss's law, then calculate both the original and projected probabilities of closed-loop observables.
The corresponding Hilbert space is much larger than the one studied here, so that calculation is left for future work.

\section{Conclusion}

We have exhibited a quantum phase transition across which $p_\pi(\boldsymbol a)=2^{-N}$ is unchanged.
On the $J_T=0$ axis of the $D_4$ chain, the $b$ bits form a transverse-field Ising chain with critical coupling $J_W=2$.
Center projection sums over $b$ and keeps the $a$ bits.
Every $a$ configuration has probability $2^{-N}$ for all $J_W$.
Therefore every function of the projected links has the same expectation value below and above the critical point.
The discarded $b$ bit is the nontrivial $D_4$ character $\chi_W$, which is unchanged by the nontrivial center element.
This identifies exactly which part of the group structure orders and why the chosen center projection does not record it.

The omitted information is visible in several independent quantities.
The $W_+$ correlations, finite-size gap, and entanglement entropy reproduce the Ising critical mode.
At $J_W=2$, $I_{\rm full}=N(N-1)/32$, whereas $I_\pi=0$.
A quench from $J_W=1$ to $3$ produces cusps in the full-state Loschmidt rate, but the projected probability remains uniform at every time.
When $J_T$ is turned on, the sampled projected Fisher information is consistent with an approximately quadratic onset and remains a small fraction of $I_{\rm full}$ over the reported finite-size parameter window.

On the $J_T=0$ axis, the one-link probabilities distinguish the disordered and ordered phases.
At every sampled nonzero $J_W$ on the vertical axis, the joint probability of two neighboring $b$ bits does not factorize, including the interval $0<J_W<2$ where the two one-link probabilities of $b$ are equal.
Both the two-link dependence and the one-link inequality are absent from the projected distribution because it is obtained by summing over all $b$ configurations.

\begin{acknowledgements}
This work was supported in part by the National Natural Science Foundation of China under Grants Nos. 12575106 and 12147214, the Basic Research Projects of Universities in Liaoning Province (Grant No.~LJ212510165024).
\end{acknowledgements}

\section*{Data availability}
The numerical data, the analysis programs, and the solver library used to produce the figures and tables are openly available in the repository at \url{https://www.modelscope.cn/datasets/nbalexis/A_quantum_phase_transition_invisible_to_center_projection_in_a_D4_chain}.

\section*{Use of generative AI}
We used Kimi 2.7 and Kimi 3.0 to generate the research code according to our specifications.
GPT-6.2 Astra assisted us in drafting and polishing the manuscript.
We have verified all results and take full responsibility for the content of this paper.

\section*{AI use disclosure}

The authors developed the programs that solve the model and carried out all production runs with the assistance of the language model kimi2.7. The authors analysed the numerical results with the assistance of GPT5.6 Sol. The authors drafted and polished the manuscript with the assistance of GPT6.2 Astra and deepseek-v4.1-flash. The authors have verified all results and take full responsibility for the content of this paper.

\bibliography{centersymmetry}

\end{document}